\documentclass[11pt]{article}
\usepackage[preprint]{acl}
\usepackage{times}
\usepackage{latexsym}
\usepackage[T1]{fontenc}
\usepackage[utf8]{inputenc}
\usepackage{microtype}
\usepackage{booktabs,amsmath,xcolor,graphicx}
\usepackage{tikz}
\usepackage{float}
\usetikzlibrary{arrows.meta,positioning,fit,backgrounds,calc}
\definecolor{cTask}{HTML}{0072B2}\definecolor{cCas}{HTML}{CC79A7}\definecolor{cSyn}{HTML}{000000}
\definecolor{cTest}{HTML}{009E73}\definecolor{cGrey}{HTML}{6B6B6B}\definecolor{cOra}{HTML}{E69F00}
\newcommand{\aptConv}{208}
\newcommand{\aptSYNF}{1{,}797}
\newcommand{\aptTurns}{4{,}303}
\newcommand{\carAllF}{1{,}027}
\newcommand{\carNewF}{2{,}000}
\newcommand{\dAMIF}{+222}
\newcommand{\dAMIFci}{[42, 308]}
\newcommand{\dBAF}{+224}
\newcommand{\dBAFci}{[45, 269]}
\newcommand{\dCasMaxF}{252}
\newcommand{\dCasMinF}{222}
\newcommand{\dOTOF}{+252}
\newcommand{\dOTOFci}{[36, 294]}
\newcommand{\dSTnvtF}{+65}
\newcommand{\dSTnvtFci}{[0, 143]}
\newcommand{\dSWF}{$-$48}
\newcommand{\dSWFci}{[$-$192, 13]}
\newcommand{\dSWT}{+47}
\newcommand{\dSWTci}{[24, 79]}
\newcommand{\dSWqaF}{$-$105}
\newcommand{\dSWqaFci}{[$-$235, $-$29]}
\newcommand{\dSWqaT}{+47}
\newcommand{\dSWqaTci}{[20, 80]}
\newcommand{\denseJstF}{1{,}489}
\newcommand{\denseJthreeF}{1{,}329}
\newcommand{\denseJtwoF}{1{,}335}
\newcommand{\detEB}{60}
\newcommand{\detMax}{63}
\newcommand{\detMin}{24}
\newcommand{\detST}{51}
\newcommand{\detSW}{63}
\newcommand{\detSYN}{24}
\newcommand{\didBAF}{+12}
\newcommand{\didBAFci}{[$-$150, 512]}
\newcommand{\didSWF}{+436}
\newcommand{\didSWFci}{[148, 785]}
\newcommand{\didSWT}{+245}
\newcommand{\didSWTci}{[112, 394]}
\newcommand{\ebBAeF}{1{,}178}
\newcommand{\ebEBeF}{942}
\newcommand{\ebSTmF}{895}
\newcommand{\ebSWeF}{1{,}330}
\newcommand{\enAMIF}{+345}
\newcommand{\enBAF}{+236}
\newcommand{\enBAFci}{[49, 661]}
\newcommand{\enConv}{96}
\newcommand{\enOTOF}{+331}
\newcommand{\enSTF}{+104}
\newcommand{\enSTFci}{[$-$77, 252]}
\newcommand{\enSTT}{+164}
\newcommand{\enSTTci}{[50, 267]}
\newcommand{\enSWF}{+388}
\newcommand{\enSWFci}{[86, 675]}
\newcommand{\exAllF}{1{,}074}
\newcommand{\exAllT}{734}
\newcommand{\exBTnewF}{$-$33}
\newcommand{\exBTnewFci}{[$-$192, 161]}
\newcommand{\exEBnewF}{$-$43}
\newcommand{\exEBnewFci}{[$-$215, 140]}
\newcommand{\exFXnewF}{$-$212}
\newcommand{\exFXnewFci}{[$-$366, $-$14]}
\newcommand{\exLKMnewF}{$+$60}
\newcommand{\exLKMnewFci}{[$-$98, 247]}
\newcommand{\exLKallF}{$+$264}
\newcommand{\exLKallFci}{[161, 415]}
\newcommand{\exLKnewF}{$+$331}
\newcommand{\exLKnewFci}{[171, 550]}
\newcommand{\exLangF}{839}
\newcommand{\exLangN}{10}
\newcommand{\exLangRankFw}{third}
\newcommand{\exLangRankTw}{fourth}
\newcommand{\exNLnewF}{$+$17}
\newcommand{\exNLnewFci}{[$-$171, 192]}
\newcommand{\exNewF}{1{,}250}
\newcommand{\exNewT}{848}
\newcommand{\exNsys}{16}
\newcommand{\exRankFw}{fourth}
\newcommand{\exRankNewFw}{sixth}
\newcommand{\exRankTw}{third}
\newcommand{\exSTnewF}{$-$177}
\newcommand{\exSTnewFci}{[$-$353, 4]}
\newcommand{\exSTnewT}{$-$167}
\newcommand{\exSTnewTci}{[$-$240, $-$107]}
\newcommand{\exShF}{1{,}923}
\newcommand{\exTOallF}{$+$161}
\newcommand{\exTOallFci}{[67, 290]}
\newcommand{\exTOnewF}{$+$214}
\newcommand{\exTOnewFci}{[64, 440]}
\newcommand{\fcBTF}{1{,}078}
\newcommand{\fcCAF}{1{,}027}
\newcommand{\fcEXF}{1{,}074}
\newcommand{\fcLKF}{824}
\newcommand{\fcTOF}{912}
\newcommand{\foldgapAMI}{279}
\newcommand{\foldgapBA}{202}
\newcommand{\foldgapOTO}{225}
\newcommand{\foldgapST}{146}
\newcommand{\foldgapSW}{183}
\newcommand{\hoCzSTFabs}{185}
\newcommand{\holdsMax}{5}
\newcommand{\holdsOverFourteen}{5.8}
\newcommand{\lkAllF}{810}
\newcommand{\lkLangF}{542}
\newcommand{\lkShF}{1{,}096}
\newcommand{\lkmLangF}{744}
\newcommand{\mrAMIsrcF}{$+$323}
\newcommand{\mrAMIsrcFci}{[55, 373]}
\newcommand{\mrBAsrcF}{$+$63}
\newcommand{\mrBAsrcFci}{[$-$17, 98]}
\newcommand{\mrOTOrangeF}{171}
\newcommand{\mrOTOsrcF}{$+$98}
\newcommand{\mrOTOsrcFci}{[7, 142]}
\newcommand{\mrSWsrcF}{$-$54}
\newcommand{\mrSWsrcFci}{[$-$149, 11]}
\newcommand{\mrSWsrcT}{$+$43}
\newcommand{\mrSWsrcTci}{[23, 71]}
\newcommand{\mrSWstF}{$-$117}
\newcommand{\mrSWstFci}{[$-$208, $-$16]}
\newcommand{\mrSWstT}{$+$36}
\newcommand{\mrSWstTci}{[16, 64]}
\newcommand{\mrSWvBAF}{$-$117}
\newcommand{\mrSWvBAFci}{[$-$185, $-$37]}
\newcommand{\mrSWvBAT}{$-$5}
\newcommand{\mrSWvBATci}{[$-$24, 14]}
\newcommand{\mrSWvOTOF}{$-$152}
\newcommand{\mrSWvOTOFci}{[$-$227, $-$49]}
\newcommand{\mrSWvOTOT}{$+$17}
\newcommand{\mrSWvOTOTci}{[$-$4, 38]}
\newcommand{\mrdidBAF}{$+$186}
\newcommand{\mrdidBAFci}{[19, 387]}
\newcommand{\mrdidOTOF}{$+$205}
\newcommand{\mrdidOTOFci}{[29, 375]}
\newcommand{\mrdidSWF}{$+$442}
\newcommand{\mrdidSWFci}{[170, 730]}
\newcommand{\mrenAMIF}{$+$361}
\newcommand{\mrenAMIFci}{[155, 546]}
\newcommand{\mrenBAF}{$+$249}
\newcommand{\mrenBAFci}{[69, 422]}
\newcommand{\mrenOTOF}{$+$303}
\newcommand{\mrenOTOFci}{[122, 431]}
\newcommand{\mrenSWF}{$+$388}
\newcommand{\mrenSWFci}{[126, 637]}
\newcommand{\nbN}{31}
\newcommand{\nbShare}{15}
\newcommand{\oyFmax}{1{,}500}
\newcommand{\oyFmin}{1{,}493}
\newcommand{\oyTmax}{994}
\newcommand{\oyTmin}{971}
\newcommand{\shCutMax}{5.2}
\newcommand{\shCutMin}{4.4}
\newcommand{\shGapMax}{65}
\newcommand{\shSYNF}{+297}
\newcommand{\shSYNT}{+145}
\newcommand{\tOneAllF}{912}
\newcommand{\tbHVBF}{$+$77}
\newcommand{\tbHVBFci}{[$-$85, 247]}
\newcommand{\tbHVBT}{$+$223}
\newcommand{\tbHVBTci}{[145, 294]}
\newcommand{\tbRefRangeF}{1{,}221--1{,}349}
\newcommand{\tbRefRangeT}{729--824}
\newcommand{\tbSTF}{$+$183}
\newcommand{\tbSTFci}{[75, 403]}
\newcommand{\tbSWF}{$+$258}
\newcommand{\tbSWFci}{[105, 418]}
\newcommand{\tbSWT}{$+$249}
\newcommand{\tbSWTci}{[180, 328]}
\newcommand{\tbSWshdF}{$-$94}
\newcommand{\tbSWshdFci}{[$-$504, 314]}
\newcommand{\txtConeA}{0.711}
\newcommand{\txtConeB}{0.660}
\newcommand{\txtCsynB}{0.652}
\newcommand{\txtCthreeA}{0.717}
\newcommand{\txtCthreeB}{0.668}
\newcommand{\txtCthreebA}{0.729}
\newcommand{\vNacc}{800}
\newcommand{\vNnew}{1{,}888}
\newcommand{\vNshort}{1{,}088}
\newcommand{\wbN}{177}
\newcommand{\wbSWF}{$-$169}
\newcommand{\wbSWFci}{[$-$281, $-$34]}
\newcommand{\xEBstF}{$-$80}
\newcommand{\xEBstFci}{[$-$131, 15]}
\newcommand{\xHVBsrcF}{$-$22}
\newcommand{\xHVBsrcFci}{[$-$130, 44]}
\newcommand{\xHVBsrcT}{+23}
\newcommand{\xHVBsrcTci}{[1, 52]}
\newcommand{\xHVBstF}{$-$102}
\newcommand{\xHVBstFci}{[$-$197, 3]}
\newcommand{\xHVBswT}{$-$24}
\newcommand{\xHVBswTci}{[$-$47, $-$1]}
\newcommand{\xQasrcF}{+57}
\newcommand{\xQasrcFci}{[$-$15, 96]}
\newcommand{\xQasrcT}{0}
\newcommand{\xQasrcTci}{[$-$19, 23]}
\newcommand{\xSWstF}{$-$128}
\newcommand{\xSWstFci}{[$-$264, $-$22]}
\newcommand{\xSWstT}{+46}
\newcommand{\xSWstTci}{[20, 77]}
\newcommand{\xSYNstF}{+302}
\newcommand{\xSYNstFci}{[8, 571]}
\newcommand{\xSYNstT}{+119}
\newcommand{\xSYNstTci}{[94, 254]}
\newcommand{\xcCt}{137}
\newcommand{\xcQa}{52}
\newcommand{\xcQb}{61}
\newcommand{\xcSt}{40}
\newcommand{\xcSum}{250}

\newcommand{\dms}{\,ms}
\hypersetup{pdftitle={Benchmark Gains in End-of-Turn Detection Only Partly Transfer: Seven Training Sources Tested on Independent Calls},pdfauthor={Amro Eid}}

\title{Benchmark Gains in End-of-Turn Detection Only Partly Transfer:\\Seven Training Sources Tested on Independent Calls}
\author{Amro Eid\\Neuvox Inc.\\\texttt{amro.eid@neuvox.ai}}

\begin{document}
\maketitle
\begin{abstract}
End-of-turn detectors decide when a caller has finished speaking. We train one architecture, a fine-tuned Whisper-tiny encoder fused with the Smart Turn v3.2 score, on seven sources (eot-bench's own calls in other languages, task-call, casual, meeting and synthetic corpora), which also differ in labels and channel. We test on eot-bench and on \aptTurns{} customer turns from independent, role-played call-centre dialogues (AppTek), with a decision rule fixed in advance. In English, the model trained on eot-bench's source beats all four outside sources on eot-bench (SpokenWOZ \enSWF\dms{} \enSWFci{} at a 5\% false-cutoff budget). On AppTek at 5\% its lead over task-call speech is not detectable (\dSWF\dms{} \dSWFci), so our pre-declared hypothesis is not supported; at 10\% the lead is small but detectable (\dSWT\dms{} \dSWTci). Casual and meeting corpora trail by \dCasMinF{} to \dCasMaxF\dms{} at 5\%, less for two of them in a post-hoc rerun with a matched recipe and three seeds. On the \vNnew{} English rows that eot-bench v1.1 added, a post-hoc test shows the lead over SpokenWOZ again (\tbSWF\dms{} \tbSWFci), mostly on accented turns; it cannot tell a pipeline effect from an advantage on agent-directed speech. NVT-Ext, trained only on outside data but selected on earlier eot-bench rows, is \exRankNewFw{} of \exNsys{} systems on those new rows and \exRankFw{} at 5\% on all v1.1 English rows; its text models need about \xcSum\dms{} of GPU time per new word, which the benchmark does not charge.  Benchmark gains should be confirmed on calls recorded through another pipeline.
\end{abstract}

\section{Introduction}
A voice agent must decide, after every pause, whether the caller has finished. Reply too early and it cuts the caller off; wait too long and the call feels slow. Modern end-of-turn detectors replace a fixed silence timer with a model that reads the audio and often the transcript \citep{skantze2021review,smartturn,livekitturn}. Much of the work on these detectors varies the model: features, architectures and modalities \citep{ekstedt2020turngpt,ekstedt2022vap,li2025easyturn}. The training data receives less attention, although it decides which pauses the model has seen.

Two practical questions follow. Which kind of conversational audio should a detector for calls be trained on? And when a model improves on a public benchmark, does the improvement come from the kind of speech in the training data or from the benchmark's own way of recording and segmenting it? The second question matters because a benchmark's training split shares its microphones, prompts, annotators and segmentation rules with its test split, so a model can learn the pipeline rather than the task \citep{torralba2011bias,recht2019imagenet}.

The closest work, \citet{sharon2026genre}, trains one streaming detector on two corpora labelled by the same pipeline, multi-turn human-to-human calls and single-turn human-to-machine speech. Conversational training reduces premature triggers, measured by frame-level F1 and latency, on in-domain sets and on an independent conversational corpus, and frozen utterance-level classifiers show the same effect on conversational speech. That design controls the labelling pipeline; ours does not, because our sources come from different corpora with their own label constructions. We instead compare seven sources with one architecture, include the benchmark's own source among them, and test whether its benchmark advantage survives on calls recorded elsewhere. We measure the delay at fixed false-cutoff budgets with the benchmark's own scoring code, which is what a deployed agent pays.

Figure~\ref{fig:design} shows the design. Our contributions are:
\begin{itemize}\setlength\itemsep{1pt}
\item A comparison of seven training sources for one architecture, on eot-bench and on independent call-centre dialogues with a decision rule declared in advance (\S\ref{sec:e1}, \S\ref{sec:eb}).
\item Evidence that the benchmark-source advantage is partly specific to the benchmark: on independent calls at the 5\% budget it is no longer detectable against task-call corpora, while it persists against casual and meeting corpora at 10\% and, for AMI, at 5\% under a matched recipe with three seeds (otoSpeech only borderline at 5\%, with seed ranges overlapping the eot-bench source) (Figure~\ref{fig:contrast}, Table~\ref{tab:mr}).
\item A post-hoc third test on the \vNnew{} English rows that eot-bench v1.1 added, where the benchmark-source lead over SpokenWOZ returns on accented turns (\S\ref{sec:v11}).
\item A detector trained on outside data only, NVT-Ext, compared with \the\numexpr\exNsys-1\relax{} systems that have committed eot-bench v1.1 results; on the unused rows it is \exRankNewFw, level with the systems after the two leaders (\S\ref{sec:ext}).
\item Ablations of data amount and of synthetic data, which gives a small, unconfirmed AUROC gain on the transcript side and hurts on the audio side (\S\ref{sec:amount}, \S\ref{sec:syn}), and an analysis of timeout cost at strict budgets (\S\ref{sec:analysis}).

\end{itemize}
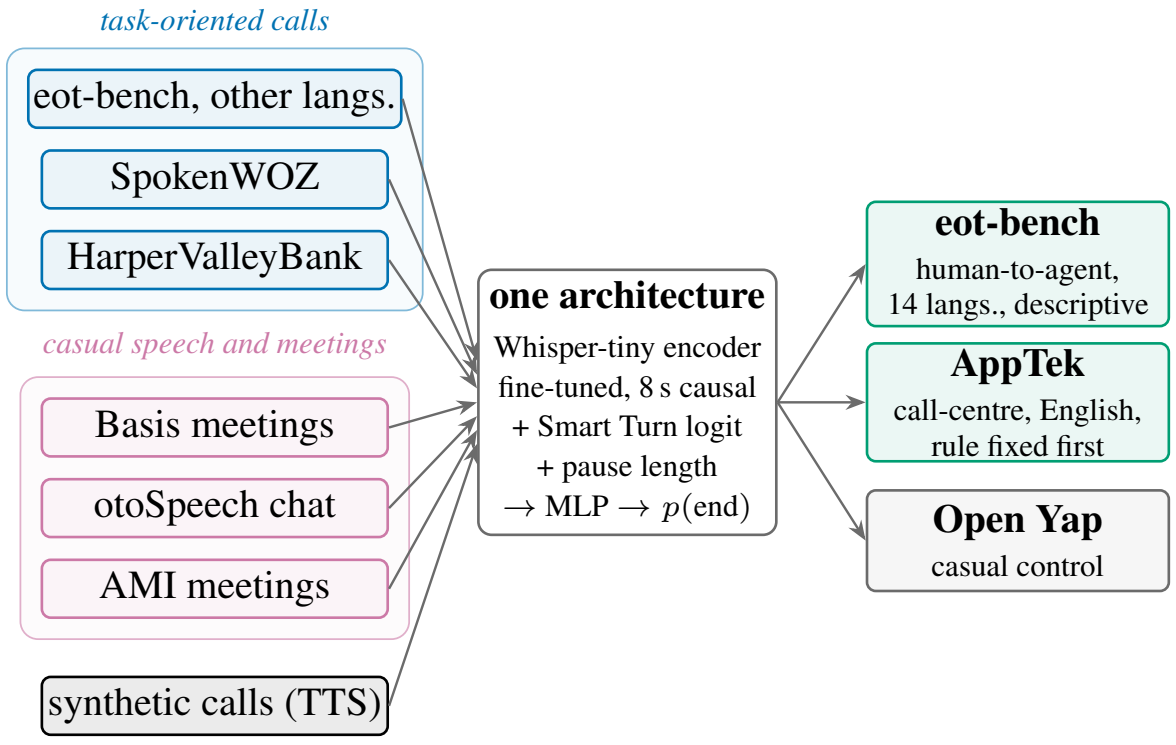
\begin{figure}[t]
\centering
\resizebox{\columnwidth}{!}{%
\begin{tikzpicture}[font=\footnotesize, node distance=1.6mm,
  src/.style={draw=#1, line width=.6pt, rounded corners=2pt, fill=#1!8, minimum width=27.5mm, minimum height=4.6mm, align=center, inner sep=1.2pt},
  box/.style={draw=cGrey, line width=.6pt, rounded corners=3pt, fill=white, align=center, inner sep=2.5pt},
  tst/.style={draw=cTest, line width=.6pt, rounded corners=2pt, fill=cTest!8, minimum width=24mm, minimum height=8mm, align=center, inner sep=1.2pt},
  arr/.style={-{Stealth[length=1.6mm]}, line width=.55pt, color=cGrey}]
\node[src=cTask] (s1) {eot-bench, other langs.};
\node[src=cTask, below=of s1] (s2) {SpokenWOZ};
\node[src=cTask, below=of s2] (s3) {HarperValleyBank};
\node[src=cCas, below=8.5mm of s3] (s4) {Basis meetings};
\node[src=cCas, below=of s4] (s5) {otoSpeech chat};
\node[src=cCas, below=of s5] (s6) {AMI meetings};
\node[src=cSyn, below=4.5mm of s6] (s7) {synthetic calls (TTS)};
\begin{scope}[on background layer]
\node[fit=(s1)(s3), draw=cTask!50, fill=cTask!3, rounded corners=4pt, inner sep=1.6mm] (g1) {};
\node[fit=(s4)(s6), draw=cCas!60, fill=cCas!3, rounded corners=4pt, inner sep=1.6mm] (g2) {};
\end{scope}
\node[font=\scriptsize\itshape, text=cTask, anchor=south] at (g1.north) {task-oriented calls};
\node[font=\scriptsize\itshape, text=cCas, anchor=south] at (g2.north) {casual speech and meetings};
\node[box, right=7mm of s4, yshift=2mm] (m) {\textbf{one architecture}\\[1pt]\scriptsize Whisper-tiny encoder\\[-1pt]\scriptsize fine-tuned, 8\,s causal\\[-1pt]\scriptsize + Smart Turn logit\\[-1pt]\scriptsize + pause length\\[-1pt]\scriptsize $\rightarrow$ MLP $\rightarrow p(\text{end})$};
\foreach \i in {1,...,7} {\draw[arr] (s\i.east) -- ($(m.west)+(0,{(4-\i)*1.1mm})$);}
\node[tst, right=7mm of m, yshift=11mm] (t1) {\textbf{eot-bench}\\\scriptsize human-to-agent,\\[-2pt]\scriptsize 14 langs., descriptive};
\node[tst, right=7mm of m] (t2) {\textbf{AppTek}\\\scriptsize call-centre, English,\\[-2pt]\scriptsize rule fixed first};
\node[tst, right=7mm of m, yshift=-11mm, draw=cGrey, fill=cGrey!6] (t3) {\textbf{Open Yap}\\\scriptsize casual control};
\foreach \t in {t1,t2,t3} {\draw[arr] (m.east) -- (\t.west);}
\end{tikzpicture}}
\caption{\textbf{Study design.} The architecture and its inputs are fixed; the training source changes, and with it the pause labels, the channel and, for four sources, the training schedule (Table~\ref{tab:train}). Every model is scored by the eot-bench harness on independent call-centre dialogues (the test that decides the main question); all but the two later models (HarperValleyBank, synthetic) are also scored on eot-bench and on casual chat.}
\label{fig:design}
\end{figure}

\section{Related work}
\paragraph{End-of-turn detection.} Endpointing started with silence timers and acoustic end-of-query models \citep{shannon2017eoq}. Current detectors read prosody and words: TurnGPT predicts turn shifts from text \citep{ekstedt2020turngpt}, voice activity projection predicts future speech activity from audio \citep{ekstedt2022vap,inoue2024multilingual}, and recent systems fuse both \citep{li2025easyturn}. Smart Turn \citep{smartturn} classifies the audio up to a pause with a Whisper-tiny encoder \citep{radford2022whisper}; LiveKit's earlier detectors read the transcript with a small language model \citep{livekitturn}, while LiveKit Turn Detector v1, the version we compare with, reads the audio directly through semantic and acoustic branches \citep{livekitv1}. \citet{sharon2026lessmore} ask which aspects of speech drive the decision. Easy Turn also predicts backchannel and wait states \citep{li2025easyturn}, and replies can be drafted before the turn ends \citep{devault2009canifinish,li2025predgen}. Our study holds one architecture fixed{} and does not propose a new one.

\paragraph{Training data for turn-taking.} \citet{sharon2026genre} isolate the speech genre of the training data under one labelling pipeline and find that conversational human-human training beats single-turn human-machine training at the frame level on every test set, including an independent corpus, and at the utterance level on conversational speech. Multilingual voice activity projection transfers poorly across languages when trained on one language \citep{inoue2024multilingual}. TurnBench evaluates detectors across interaction types \citep{jiang2026turnbench}. We vary seven sources rather than two, include the benchmark's own source, and report delay at fixed false-cutoff budgets under the benchmark's policy sweep. Our results agree with \citet{sharon2026genre} that call-like training transfers to call-like test data.

\paragraph{Synthetic data.} OpenETD mixes TTS speech with web speech for end-of-turn training \citep{ok2025speculativeetd}, Syn-TurnTurk generates Turkish dialogues with language models \citep{bayrak2026synturnturk}, and the Smart Turn training set mixes human and synthetic clips \citep{smartturndata32}. We test synthetic data separately on the transcript side and on the audio side.

\paragraph{Benchmark-specific gains.} Models can learn properties of a dataset's collection process \citep{torralba2011bias}, and re-collected test sets expose such gains \citep{recht2019imagenet}. Benchmark results also depend on evaluation choices and run-to-run variance \citep{dehghani2021lottery,bouthillier2021variance}. Our independent test is not a controlled re-collection of eot-bench in that sense: it changes the recording, the speakers and the interaction partner at once.

\section{Study design}
\label{sec:design}
\subsection{Task, scoring and budgets}
\label{sec:task}
A \emph{turn} is one speaker's audio until the other party replies. Each silence of at least 0.1\,s inside a turn is a \emph{hold} if it lasts 0.2 to 5\,s; the final silence is the \emph{end of turn}. A detector scores each silence at \emph{checks} 0.2, 0.4, \dots, 1.4\,s into it, using only audio up to the check. We use the unmodified eot-bench harness \citep{eotbench} in \emph{first-crossing} mode. A policy has three settings: a threshold, an action delay and a timeout. It fires at the first check whose score exceeds the threshold, and never before the action delay. A hold is a \emph{false cutoff} if the policy fires before the speaker resumes, or if the timeout passes inside the hold. An end of turn the policy never detects costs the full timeout. The harness sweeps thresholds 0 to 1 (step 0.01), action delays 0.2 to 1.0\,s and timeouts 1.0 to 3.5\,s. The \emph{delay at a budget} is the mean end-of-turn delay of the fastest policy whose false-cutoff rate is at most 5\% or 10\%; we call these the 5\% and 10\% budgets. The harness takes each silence's length from the data, not from the last check, so the \holdsOverFourteen\% of AppTek holds longer than 1.4\,s keep their full length (up to \holdsMax\,s), and every system is scored on identical holds and turn ends.

\subsection{The architecture and its training}
\label{sec:recipe}
The model takes the last 8\,s of the caller's audio before the check (left zero-padded, waveform normalised on its real samples), encodes it with a fine-tuned Whisper-tiny encoder \citep{radford2022whisper} and attention-pools the 400 frames to 384 dimensions. A two-layer MLP (128 hidden units) reads the pooled vector with two standardised scalars, the Smart Turn v3.2 logit on the same audio and the pause length so far, and outputs the end-of-turn logit. The AMI model was trained without the Smart Turn input, so we compare it with an eot-bench-source model also trained without it (\emph{input-matched} comparison). Training uses binary cross-entropy on pause checks, AdamW, batch 32, gain and noise augmentation, and early stopping on held-out conversations of the same source. Each source gets one training run with seed 640, on one 6\,GB consumer GPU; \S\ref{sec:mr} adds a rerun with a matched schedule and three seeds. The schedules differ (Table~\ref{tab:train}): SpokenWOZ, Basis, otoSpeech and AMI used a higher encoder learning rate, a 300-step rather than 100-step checkpoint grid (keeping a checkpoint after 0.20 to 0.29 epochs), and turn-end checks taken after the other party had started speaking.

\begin{table*}[t]\centering\small\setlength{\tabcolsep}{5pt}
\begin{tabular}{@{}lllllr@{}}\toprule
Source & Domain & Languages & Licence & Pause labels from & Train queries \\\midrule
eot-bench (other langs.) & agent task calls & 12 of 14 & CC BY 4.0 & benchmark spans & 31.7k \\
SpokenWOZ & human task calls, 8 kHz & en & CC BY-NC 4.0 & dialogue turns & 47.0k \\
HarperValleyBank & simulated bank calls, 8 kHz & en & CC BY 4.0 & VAD spans & 29.3k \\
Basis & online meetings & multi & Basis licence & word gaps & 71.6k \\
otoSpeech & two-party talk, 6 types & en & non-commercial & segment times & 43.5k \\
Synthetic (TTS) & TTS agent-call turns & en & CC BY 4.0 voices & VAD spans & 32.6k \\
AMI & meetings, headset & en & CC BY 4.0 & word gaps & 32.8k \\
\bottomrule\end{tabular}
\caption{\textbf{Training sources.} Every source trains the same architecture (\S\ref{sec:recipe}); Table~\ref{tab:train} gives each schedule. SpokenWOZ and HarperValleyBank are 8\,kHz telephone audio; Basis, otoSpeech and AMI are wideband. Train queries: pause checks used for gradient steps, after removing each source's own early-stopping conversations. eot-bench: the fold model that is scored on a language trained on the other 12 languages, never on that language or its pair partner (counts shown for the English--Chinese fold).}
\label{tab:sources}\end{table*}

\subsection{Training sources}
Table~\ref{tab:sources} lists the sources. \emph{eot-bench, other languages}: eot-bench's 14 languages are grouped into seven pairs, and the model that scores a language was trained on the development halves of the other 12, so it never heard that language or its pair partner; for English this means no English data at all. \emph{SpokenWOZ} \citep{si2023spokenwoz}: human-to-human task-oriented phone calls (8\,kHz), customer channel. \emph{HarperValleyBank} \citep{wu2020harper}: simulated banking contact-centre calls (8\,kHz) with separate caller and agent channels. \emph{Basis} \citep{basis1500}: speaker-separated online meetings in many languages. \emph{otoSpeech} \citep{otospeech}: two-party conversations on assigned topics in six categories, recorded on separate channels at 48\,kHz and resampled to 16\,kHz; we used the first 100 of its 420 conversations, 16 of them task-oriented. \emph{AMI} \citep{carletta2005ami}: meetings recorded with headsets. \emph{Synthetic calls}: 3{,}000 English caller turns from dialogues written for this study (\S\ref{sec:syn}). We synthesised them with Chatterbox Multilingual \citep{chatterbox}, cloning voices from the Smart Turn training clips \citep{smartturndata32}. Each turn is synthesised in one pass and cut open at its marked pause points, at word ends found by forced alignment, so the speech before a hold keeps mid-sentence prosody; pauses are inserted at the cuts (\S\ref{sec:syn}), and a phone channel is simulated during training.

\subsection{Test sets}
\emph{eot-bench} \citep{eotbench} has about 400 user turns per language in 14 languages from human-to-agent calls; English has 400 turns from \enConv{} conversations. The author used eot-bench to select models during earlier development of this recipe, so its numbers are descriptive. \emph{AppTek} \citep{apptek} contains role-played support calls between a human agent and a human customer in 14 English accents. Its card states that it is not intended for training, and we never train on it. We took the first 15 calls per accent after sorting by the SHA-256 of their file paths (210 calls; 208 have a customer channel). \nbN{} of the 208 customer channels (\nbShare\%) are band-limited to telephone bandwidth; the rest are wideband. From these we built \aptTurns{} customer turns with 7{,}979 holds, with the same rules for every model: customer channel, a turn ends when the agent speaks, silences from Silero VAD \citep{silero}, and the eot-bench schema, so the harness scores it unchanged. AppTek therefore tests transfer to task-oriented call-centre speech recorded through another pipeline, not to speech addressed to a voice agent. \emph{Open Yap} \citep{openyap} is a sample of casual two-channel chats (711 turns, 16 conversations). Every model sits at its timeout there at 5\%, so this control is uninformative about the models (Appendix~\ref{app:extra}). eot-bench v1.1 later added \vNacc{} accented English turns and \vNshort{} short replies; we used them once, after all other results, as a third test (\S\ref{sec:v11}).

\subsection{Hypotheses, decision rule and statistics}
The hypotheses and decision rule were written in a self-timestamped protocol (not externally registered), before any AppTek number existed for the outside-trained models. A 1{,}000-turn pilot had already given point estimates for the eot-bench-source models and Smart Turn, which favoured H1. The rule was made concrete (pairs, budgets, interval method) in an amendment written after that pilot and before the main run. \textbf{H1}: agent-directed call speech transfers better than other conversational speech. \textbf{H2}: the eot-bench-source gain comes from eot-bench's own recording and annotation pipeline. H1 is supported if, at 5\% on AppTek, the eot-bench-source model is faster than every input-matched outside model with a 95\% interval excluding zero. The H2 criterion is met if that model is not faster than Smart Turn used as is. This is an absence-of-evidence criterion, so it cannot confirm H2 on its own. These are operational rules: H1 tests whether the eot-bench-source model beats each of four specific outside models, and since AppTek's customers address human agents, it does not test agent-directed speech as such.

Intervals are paired percentile bootstraps over the \aptConv{} AppTek conversations (1{,}000 resamples, the same draws for every system), with the policy re-selected inside each resample. H1 requires all four comparisons to pass, so the decision needs no multiplicity correction; the other intervals are uncorrected and descriptive. The delay at a budget picks the best policy on the same data it reports, which is optimistic. As a check, we choose the policy on a random half of the conversations and score it on the other half, 500 times. Held-out delays at 5\% are within \shGapMax\dms{} of the in-sample values. The realised false-cutoff rate is \shCutMin{} to \shCutMax\%, and every difference we interpret keeps its sign (Appendix~\ref{app:split}). For eot-bench English we use the same conversation bootstrap over its \enConv{} conversations. We also give sign tests over the seven folds, but the fold models share 10 of their 12 training languages and one seed, so those $p$-values are descriptive only.

\section{Results}
\subsection{Independent call-centre dialogues (confirmatory)}
\label{sec:e1}
\begin{table*}[t]\centering\footnotesize\setlength{\tabcolsep}{2.4pt}
\begin{tabular}{@{}lrrrrrr@{}}\toprule
& \multicolumn{3}{c}{5\% false-cutoff budget} & \multicolumn{3}{c}{10\% false-cutoff budget} \\\cmidrule(lr){2-4}\cmidrule(l){5-7}
Training data & Delay [95\% CI] & $\Delta_{\text{src}}$ [95\% CI] & $\Delta_{\text{ST}}$ [95\% CI] & Delay & $\Delta_{\text{src}}$ [95\% CI] & $\Delta_{\text{ST}}$ [95\% CI] \\\midrule
none (Smart Turn) & 1{,}495 [1{,}271, 1{,}664] & $+$80 [$-$15, 131] & -- & 896 & $+$1 [$-$22, 30] & -- \\
\midrule
eot-bench (other langs.) & 1{,}415 [1{,}245, 1{,}615] & -- & $-$80 [$-$131, 15] & 895 & -- & $-$1 [$-$30, 22] \\
SpokenWOZ & 1{,}367 [1{,}225, 1{,}468] & $-$48 [$-$192, 13] & $-$128 [$-$264, $-$22] & 942 & $+$47 [24, 79] & $+$46 [20, 77] \\
HarperValleyBank$^\dagger$ & 1{,}393 [1{,}248, 1{,}523] & $-$22 [$-$130, 44] & $-$102 [$-$197, 3] & 918 & $+$23 [1, 52] & $+$22 [$-$3, 51] \\
Basis & 1{,}639 [1{,}383, 1{,}767] & $+$224 [45, 269] & $+$144 [$-$22, 210] & 1{,}018 & $+$123 [82, 160] & $+$122 [72, 158] \\
otoSpeech & 1{,}667 [1{,}376, 1{,}761] & $+$252 [36, 294] & $+$172 [$-$23, 229] & 980 & $+$85 [64, 117] & $+$84 [61, 117] \\
Synthetic (TTS)$^\dagger$ & 1{,}797 [1{,}500, 2{,}000] & $+$382 [74, 627] & $+$302 [8, 571] & 1{,}015 & $+$120 [100, 251] & $+$119 [94, 254] \\
\midrule
eot-bench, no ST & 1{,}454 [1{,}249, 1{,}624] & -- & $-$41 [$-$125, 29] & 892 & -- & $-$4 [$-$34, 20] \\
AMI & 1{,}676 [1{,}435, 1{,}815] & $+$222 [42, 308] & $+$181 [0, 268] & 1{,}006 & $+$114 [80, 144] & $+$110 [78, 138] \\
\bottomrule\end{tabular}
\caption{\textbf{Independent call-centre dialogues (AppTek, 4{,}303 customer turns, 208 conversations).} Mean end-of-turn delay in ms (lower is better) of the fastest policy whose false-cutoff rate is at most 5\% or 10\%; unmodified eot-bench harness, first crossing. Every $\Delta$ is this row minus a reference, so a positive $\Delta$ means the row is slower. $\Delta_{\text{src}}$: reference = the input-matched eot-bench-source model (upper block: with the Smart Turn input; lower block: without it). $\Delta_{\text{ST}}$: reference = Smart Turn v3.2 used as is. Intervals: 1{,}000 paired resamples of conversations, policy re-selected in each. $^\dagger$Added after the confirmatory test; declared before their own numbers; exploratory.}
\label{tab:e1}\end{table*}

\begin{figure*}[t]
\centering\includegraphics[width=\textwidth]{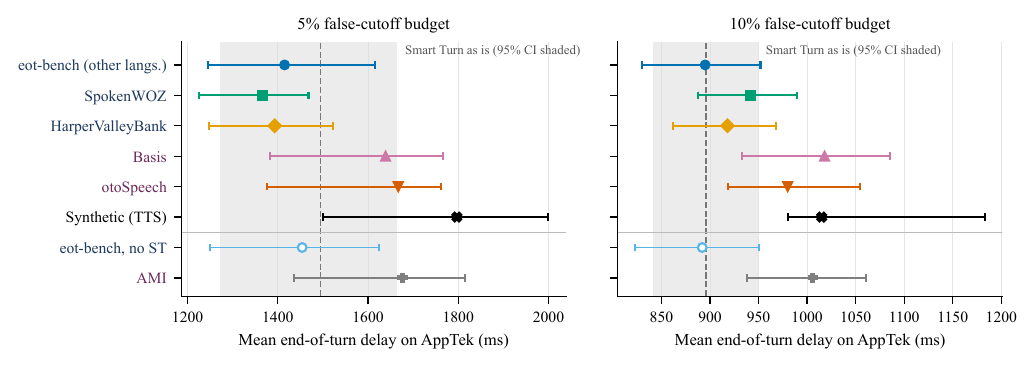}
\caption{\textbf{On independent calls, task-call sources are at or below Smart Turn used as is at 5\%; casual, meeting and synthetic sources are above it at 10\%.} Mean end-of-turn delay on \aptTurns{} AppTek customer turns with 95\% conversation-bootstrap intervals. Grey band and dashed line: Smart Turn v3.2 used as is. Label colour: task-oriented calls (blue), casual speech and meetings (purple), synthetic (black). The two rows below the thin line were trained without the Smart Turn input and form their own input-matched pair (Table~\ref{tab:e1}, lower block).}
\label{fig:sources}
\end{figure*}

Table~\ref{tab:e1} and Figure~\ref{fig:sources} give the result. Against casual speech and meetings, the eot-bench-source model is faster with intervals excluding zero at both budgets; with a matched recipe and three seeds the 5\% Basis gap is no longer detectable (\S\ref{sec:mr}). At 5\%, Basis is \dBAF\dms{} \dBAFci{} slower, otoSpeech \dOTOF\dms{} \dOTOFci{} and AMI \dAMIF\dms{} \dAMIFci{} (AMI against the no-Smart-Turn model). Against SpokenWOZ it is not faster: at 5\% SpokenWOZ is \(48\)\dms{} faster on point estimate (\dSWF\dms{} \dSWFci, SpokenWOZ minus eot-bench source). At 10\%, SpokenWOZ is slower (\dSWT\dms{} \dSWTci). Against Smart Turn used as is, the eot-bench-source model is \(80\)\dms{} faster at 5\% with an interval including zero (eot-bench source minus Smart Turn \xEBstF\dms{} \xEBstFci), and indistinguishable at 10\%.

By the rule fixed in advance, \textbf{H1 is not supported}: SpokenWOZ, one of the four input-matched outside models, is not beaten. \textbf{The H2 criterion is met}: the eot-bench-source model is not clearly faster than Smart Turn used as is. Neither result says the gain is all pipeline, because the eot-bench-source model still beats every casual and meeting source. On independent calls at 5\%, the task-call sources we tested were not detectably worse than the eot-bench source; at 10\% the eot-bench source is slightly faster than SpokenWOZ and HarperValleyBank. The casual and meeting sources were worse at both budgets.

The comparison with Smart Turn used as is ($\Delta_{\text{ST}}$ in Table~\ref{tab:e1}) gives a second view. At 5\%, SpokenWOZ training is faster than standalone Smart Turn (\xSWstF\dms{} \xSWstFci), and HarperValleyBank and the eot-bench source are faster on point estimate. At 10\%, no source beats Smart Turn used as is. SpokenWOZ is slower by \xSWstT\dms{} \xSWstTci, while Basis, otoSpeech, AMI and synthetic calls are 84 to 122\dms{} slower with intervals excluding zero. Task-call training helps at the strict budget, but at the looser one SpokenWOZ is slower than standalone Smart Turn. Casual, meeting and synthetic training hurts at the looser budget.

HarperValleyBank was added after this test, motivated by its result, and is exploratory. It also failed its own declared check, which required an interval against Smart Turn that excludes zero at 5\% (HarperValleyBank minus Smart Turn: \xHVBstF\dms{} \xHVBstFci). It is not distinguishable from the eot-bench-source model at 5\% (\xHVBsrcF\dms{} \xHVBsrcFci, HarperValleyBank minus eot-bench source) and is slightly slower at 10\% (\xHVBsrcT\dms{} \xHVBsrcTci), while it is faster than SpokenWOZ there (\xHVBswT\dms{} \xHVBswTci). Its turns were built with the same VAD and turn rules as AppTek, so part of its match may be a pipeline match.

A post hoc channel check: SpokenWOZ and HarperValleyBank are telephone audio, as are \nbShare\% of AppTek customer channels. On the \wbN{} wideband conversations alone, SpokenWOZ minus the eot-bench source is \wbSWF\dms{} \wbSWFci{} at 5\%, so on that subset SpokenWOZ is detectably faster, and the casual and meeting sources stay slower; a telephone-band match does not explain the SpokenWOZ result.

\subsection{eot-bench, and the contrast between the two tests}
\label{sec:eb}
\begin{table}[t]\centering\small\setlength{\tabcolsep}{3.4pt}
\begin{tabular}{@{}lrrrr@{}}\toprule
& \multicolumn{2}{c}{14-language mean} & \multicolumn{2}{c}{English} \\\cmidrule(lr){2-3}\cmidrule(l){4-5}
Training data & @5\% & @10\% & @5\% & @10\% \\\midrule
Smart Turn as is & 895 & 670 & 1{,}045 & 723 \\\midrule
eot-bench (other langs.) & 749 & 474 & 942 & 559 \\
SpokenWOZ & 932 & 709 & 1{,}330 & 852 \\
Basis & 952 & 703 & 1{,}178 & 796 \\
otoSpeech & 974 & 712 & 1{,}273 & 788 \\
eot-bench{,} no ST & 719 & 469 & 942 & 507 \\
AMI & 998 & 753 & 1{,}287 & 838 \\
\bottomrule\end{tabular}
\caption{\textbf{eot-bench (descriptive).} Delay in ms, first crossing, 0.2--1.4\,s checks. The eot-bench-source models score each language with the fold model that saw neither it nor its pair partner. Smart Turn as is: its committed predictions (checks every 0.1\,s), scored at the first crossing here; Table~\ref{tab:ext} scores them at their declared 0.2\,s check. English: the conversation-bootstrap sweep used in the text. eot-bench was used for model selection in earlier work by the author, so these numbers are not a confirmatory test.}
\label{tab:eb}\end{table}

On eot-bench (Table~\ref{tab:eb}) the eot-bench-source model scores English at \ebEBeF\dms{} at 5\%, without having seen English, while the outside models need \ebBAeF{} to \ebSWeF\dms. Across the 14 languages every outside model is slower than the input-matched eot-bench-source model in all seven folds, and so is Smart Turn used as is (mean fold gaps at 5\%: \foldgapSW, \foldgapBA, \foldgapOTO, \foldgapAMI{} and \foldgapST\dms{} for SpokenWOZ, Basis, otoSpeech, AMI and Smart Turn). No outside model improves on Smart Turn used as is (\ebSTmF\dms, 14-language mean). The stand-alone HarperValleyBank and synthetic models were added later and not scored on eot-bench (HarperValleyBank audio enters one scored detector, Appendix~\ref{app:proxy}): each eot-bench evaluation in this project was counted, and we spent none on models that were not selection candidates.

\begin{figure}[t]
\centering\includegraphics[width=\columnwidth]{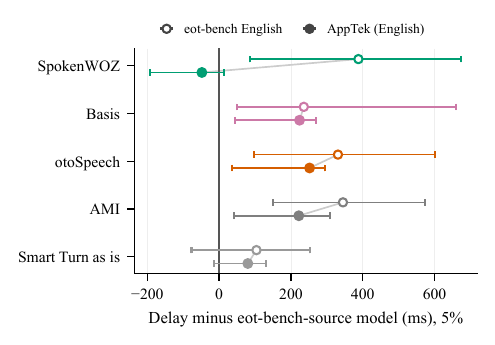}
\caption{\textbf{In English at 5\%, the eot-bench-source lead over SpokenWOZ is not detectable on independent calls; its lead over casual speech and meetings is.} Delay minus the input-matched eot-bench-source model at 5\%, 95\% conversation-bootstrap intervals. Open: eot-bench English (\enConv{} conversations). Filled: AppTek (English, \aptConv{} conversations). Positive values: the eot-bench-source model is faster.}
\label{fig:contrast}
\end{figure}

Figure~\ref{fig:contrast} sets the two English tests side by side, so language is held constant. For the casual and meeting corpora the gap is large on both: Basis \enBAF\dms{} \enBAFci{} on eot-bench and \dBAF\dms{} on AppTek, otoSpeech \enOTOF{} and \dOTOF, AMI \enAMIF{} and \dAMIF. For SpokenWOZ it falls from \enSWF\dms{} \enSWFci{} on eot-bench to \dSWF\dms{} \dSWFci{} on AppTek. At 5\%, a task-call corpus from another pipeline is not distinguishable from the eot-bench-source model on independent calls but is far behind it on eot-bench. Smart Turn used as is is also slower than the eot-bench-source model on eot-bench English (\enSTF\dms{} \enSTFci{} at 5\%, \enSTT\dms{} \enSTTci{} at 10\%). The two tests have independent conversations, so the change between them has its own interval: for SpokenWOZ it is \didSWF\dms{} \didSWFci{} at 5\% and \didSWT\dms{} \didSWTci{} at 10\%. For the casual and meeting corpora it is smaller and its 5\% intervals include zero (Basis \didBAF{} \didBAFci); with a matched schedule it is positive for Basis and otoSpeech too (\S\ref{sec:mr}). This is consistent with the eot-bench-source model learning properties of eot-bench's own pipeline, on top of call speech in general. It does not prove it: AppTek differs from eot-bench in more than the pipeline (human agents, accents, role-play). New rows from eot-bench's own release give a third test (\S\ref{sec:v11}).

\subsection{Matched training schedule and seeds (post hoc)}
\label{sec:mr}
\begin{table*}[t]\centering\footnotesize\setlength{\tabcolsep}{2.2pt}
\resizebox{\textwidth}{!}{\begin{tabular}{@{}lrrrrrrrr@{}}\toprule
& \multicolumn{4}{c}{AppTek, 5\% budget} & \multicolumn{3}{c}{AppTek, 10\% budget} & eot-bench en, 5\% \\\cmidrule(lr){2-5}\cmidrule(lr){6-8}\cmidrule(l){9-9}
Training data & Delay (seeds) & $\Delta_{\text{src}}$ & $\Delta_{\text{ST}}$ & Orig. & Delay (seeds) & $\Delta_{\text{src}}$ & $\Delta_{\text{ST}}$ & $\Delta_{\text{src}}$ \\\midrule
eot-bench src. & 1{,}432 (1{,}415--1{,}446) & -- & $-$63 [$-$115, 15] & 1{,}415 & 890 (881--895) & -- & $-$6 [$-$31, 19] & -- \\
\midrule
SpokenWOZ & 1{,}378 (1{,}344--1{,}418) & $-$54 [$-$149, 11] & $-$117 [$-$208, $-$16] & 1{,}367 & 932 (899--979) & $+$43 [23, 71] & $+$36 [16, 64] & $+$388 [126, 637] \\
Basis & 1{,}495 (1{,}455--1{,}568) & $+$63 [$-$17, 98] & 0 [$-$78, 55] & 1{,}639 & 937 (909--963) & $+$47 [30, 72] & $+$41 [23, 67] & $+$249 [69, 422] \\
otoSpeech & 1{,}530 (1{,}428--1{,}599) & $+$98 [7, 142] & $+$35 [$-$50, 95] & 1{,}667 & 916 (877--939) & $+$26 [10, 50] & $+$20 [5, 43] & $+$303 [122, 431] \\
AMI & 1{,}756 (1{,}726--1{,}798) & $+$323 [55, 373] & $+$261 [0, 331] & 1{,}676 & 1{,}002 (1{,}001--1{,}003) & $+$112 [88, 149] & $+$106 [83, 145] & $+$361 [155, 546] \\
\bottomrule\end{tabular}}
\caption{\textbf{Matched rerun on AppTek (post hoc).} The four outside sources retrained with the eot-bench-source schedule (encoder learning rate $2{\cdot}10^{-5}$, checkpoint every 100 steps, 1.5 epochs, Smart Turn input for all, no checks after the other party starts), three seeds each (640--642), and the eot-bench-source model with seeds 641 and 642 added to Table~\ref{tab:e1}'s seed 640. Delay: mean over the three seeds, in ms. $\Delta$: difference of the seed means, row minus reference, with 95\% intervals from the same 1{,}000 conversation resamples as Table~\ref{tab:e1} (seed mean inside each resample; seed variation is not part of the interval). Orig.: the single original model's 5\% delay in Table~\ref{tab:e1} (the original AMI model had no Smart Turn input). eot-bench en: the same models on eot-bench English (96 conversations, descriptive). Declared and run after every source's AppTek result was known.}
\label{tab:mr}\end{table*}

The four outside sources of Table~\ref{tab:e1} were trained with a higher encoder learning rate and a coarser checkpoint grid than the eot-bench source, and with turn-end checks after the other party had started speaking (Table~\ref{tab:train}). After all AppTek results were known, we retrained them with the eot-bench-source recipe, three seeds each, and added two seeds of the eot-bench-source model (Table~\ref{tab:mr}). The finer grid did not remove the early stopping: the outside sources still kept checkpoints at 0.05 to 0.62 epochs.

The task-call result does not change. SpokenWOZ minus the eot-bench source is \mrSWsrcF\dms{} \mrSWsrcFci{} at 5\% and \mrSWsrcT\dms{} \mrSWsrcTci{} at 10\%, and SpokenWOZ is faster than Smart Turn used as is at 5\% (\mrSWstF\dms{} \mrSWstFci) and slower at 10\% (\mrSWstT\dms{} \mrSWstTci). The casual-corpus gaps shrink at 5\%: Basis is \mrBAsrcF\dms{} \mrBAsrcFci{} slower than the eot-bench source (\dBAF{} in Table~\ref{tab:e1}), now with an interval including zero, and otoSpeech \mrOTOsrcF\dms{} \mrOTOsrcFci{} (\dOTOF). The recipe changed four things at once (learning rate, checkpoint grid, epochs, checks after the other party), and the same-seed change for these two sources (about 70\,ms) is smaller than their seed ranges, so we cannot attribute the shrinkage to the schedule alone. At 10\% all three casual and meeting sources stay slower with intervals excluding zero, and AMI, now with the Smart Turn input, stays far behind at both budgets (\mrAMIsrcF\dms{} \mrAMIsrcFci{} at 5\%). SpokenWOZ remains faster than Basis and otoSpeech at 5\% (\mrSWvBAF\dms{} \mrSWvBAFci{} and \mrSWvOTOF\dms{} \mrSWvOTOFci) but not at 10\% (\mrSWvBAT\dms{} \mrSWvBATci{} and \mrSWvOTOT\dms{} \mrSWvOTOTci). Seeds matter: single runs of one source differ by up to \mrOTOrangeF\dms{} at 5\% (otoSpeech), so single-run differences of that size in Table~\ref{tab:e1} are not reliable.

On eot-bench English the matched models stay far behind the eot-bench-source model (SpokenWOZ \mrenSWF\dms{} \mrenSWFci, Basis \mrenBAF{} \mrenBAFci, otoSpeech \mrenOTOF{} \mrenOTOFci, AMI \mrenAMIF{} \mrenAMIFci{} at 5\%). The change between the two tests keeps its sign and now excludes zero for three sources at 5\% (SpokenWOZ \mrdidSWF\dms{} \mrdidSWFci, Basis \mrdidBAF{} \mrdidBAFci, otoSpeech \mrdidOTOF{} \mrdidOTOFci) and for all four at 10\%. Under a matched schedule, the eot-bench-source lead is large on eot-bench and much smaller on independent calls for every source except AMI at 5\%. The protocol declared the differences against the eot-bench source and Smart Turn and the eot-bench English scores; the SpokenWOZ-versus-casual differences and the change between the two tests were added after seeing them.

\subsection{A third test: new rows from the benchmark's release (post hoc)}
\label{sec:v11}
\begin{table*}[t]\centering\footnotesize\setlength{\tabcolsep}{2.6pt}
\begin{tabular}{@{}lrrrrrrr@{}}\toprule
& \multicolumn{4}{c}{eot-bench v1.1, new rows: delay (ms)} & \multicolumn{2}{c}{new rows: $\Delta_{\text{src}}$ [95\% CI]} & AppTek \\\cmidrule(lr){2-5}\cmidrule(lr){6-7}\cmidrule(l){8-8}
Training data & accented @5\% & short @5\% & all new @5\% & @10\% & @5\% & @10\% & $\Delta_{\text{src}}$ @5\% \\\midrule
eot-bench src. & 1{,}014 & 1{,}915 & 1{,}293 & 789 & -- & -- & -- \\
SpokenWOZ & 1{,}329 & 1{,}821 & 1{,}551 & 1{,}038 & $+$258 [105, 418] & $+$249 [180, 328] & $-$54 [$-$149, 11] \\
Basis & 1{,}202 & 1{,}961 & 1{,}526 & 994 & $+$233 [94, 344] & $+$205 [153, 286] & $+$63 [$-$17, 98] \\
otoSpeech & 1{,}250 & 2{,}105 & 1{,}618 & 1{,}037 & $+$325 [168, 473] & $+$247 [185, 321] & $+$98 [7, 142] \\
AMI & 1{,}433 & 2{,}410 & 1{,}865 & 1{,}225 & $+$572 [338, 747] & $+$435 [336, 552] & $+$323 [55, 373] \\
\midrule
HarperValleyBank & 1{,}216 & 1{,}618 & 1{,}370 & 1{,}012 & $+$77 [$-$85, 247] & $+$223 [145, 294] & $-$22 [$-$130, 44] \\
Synthetic (TTS) & 1{,}500 & 2{,}500 & 1{,}949 & 1{,}230 & $+$656 [345, 838] & $+$441 [325, 604] & $+$382 [74, 627] \\
Smart Turn as is & 1{,}214 & 2{,}452 & 1{,}476 & 996 & $+$183 [75, 403] & $+$206 [140, 279] & $+$80 [$-$15, 131] \\
\bottomrule\end{tabular}
\caption{\textbf{A third test: the 1{,}888 English rows that eot-bench v1.1 added} (800 accented turns, 1{,}088 short replies; scored once, post hoc). Upper block: matched recipe, mean of three seeds (Table~\ref{tab:mr}); lower block: the single runs of Table~\ref{tab:e1} and Smart Turn used as is. $\Delta_{\text{src}}$: row minus the three-seed eot-bench-source model for every row (its seeds span \tbRefRangeF\,ms at 5\% and \tbRefRangeT\,ms at 10\% on the new rows; in the matched block every model has the Smart Turn input). Intervals: 1{,}000 resamples of 1{,}882 units (an accented turn, or a short reply with its sibling cuts). AppTek: the difference on AppTek against the eot-bench-source model of Table~\ref{tab:mr} (upper block) or Table~\ref{tab:e1} (lower block), for contrast. There are 1{,}082 short-reply units because six source utterances were cut twice. All intervals here are uncorrected and descriptive.}
\label{tab:v11}\end{table*}

eot-bench v1.1 added \vNacc{} accented English turns and \vNshort{} short replies, half of which stop at a mid-turn pause; no model of this study had been scored on them. We scored the frozen models once, under a protocol written before the read (Table~\ref{tab:v11}). These are new speakers and turn types released through the benchmark's own pipeline, so they give a partial check on the two readings of \S\ref{sec:eb}: a lead that comes from call speech in general should shrink as on AppTek, and a lead that comes from the pipeline should stay as on eot-bench. It stays. With the matched recipe, every outside source is slower than the eot-bench-source model on the combined new rows and on accented turns, SpokenWOZ by \tbSWF\dms{} \tbSWFci{} at 5\% and \tbSWT\dms{} \tbSWTci{} at 10\%, against \mrSWsrcF\dms{} on AppTek, although the model that scores English never trained on English. On short replies alone the 5\% differences are not detectable (SpokenWOZ \tbSWshdF\dms{} \tbSWshdFci), and at 5\% several models stay at the timeout there; the lead is carried by the accented turns. Smart Turn used as is is slower than the eot-bench-source model with an interval excluding zero (\tbSTF\dms{} \tbSTFci{} at 5\%); on AppTek the point estimate has the same sign but the interval includes zero. HarperValleyBank, whose turns were built with AppTek's rules, is not detectably slower at 5\% (\tbHVBF\dms{} \tbHVBFci) but is at 10\% (\tbHVBT\dms{} \tbHVBTci). The new rows differ from AppTek in more than the pipeline (agent-directed calls, the accents LiveKit chose, a single agent prompt as context), so this does not separate the pipeline reading from an advantage on agent-directed speech; it does show that the lead is not specific to the 400 English turns that earlier models were selected on.

\subsection{Source or amount?}
\label{sec:amount}
\begin{figure}[t]
\centering\includegraphics[width=\columnwidth]{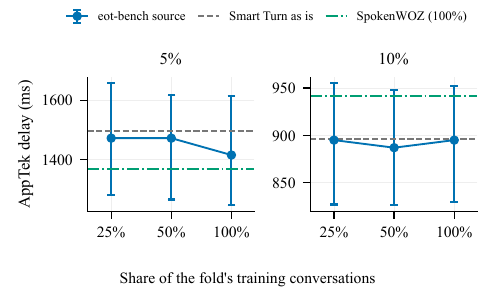}
\caption{\textbf{No clear loss from less eot-bench-source data (one fold, one seed).} The English--Chinese fold model trained on 25\%, 50\% and 100\% of its training conversations with the same number of steps (1{,}485), scored on AppTek; 95\% intervals.}
\label{fig:amount}
\end{figure}

The eot-bench-source model has fewer training checks (31.7k) than SpokenWOZ (47.0k) or Basis (71.6k), so amount does not explain its lead over the casual sources. To test amount within the source, we retrain the English--Chinese fold model on 25\% and 50\% of its training conversations with the number of steps held fixed, so the smaller sets see more epochs (Figure~\ref{fig:amount}). Neither subset is clearly slower on AppTek. The 25\% model minus the full model is \xQasrcF\dms{} \xQasrcFci{} at 5\% and \xQasrcT\dms{} \xQasrcTci{} at 10\%. At 5\% both subsets have higher point estimates, so a smaller loss cannot be ruled out. A quarter of the source, about 8k checks, is still faster than all 47k SpokenWOZ checks at 10\% (SpokenWOZ minus 25\%: \dSWqaT\dms{} \dSWqaTci) and slower at 5\% (\dSWqaF\dms{} \dSWqaFci). This is one fold and one seed per amount.

\section{One synthetic-call pipeline: an unconfirmed text gain, an audio loss}
\label{sec:syn}
\paragraph{Data.} The call dialogues were written for this study by an AI assistant from dialogue flows, phrase banks and random slot values: 10{,}800 dialogues in English and the 13 other eot-bench languages. They target pauses that look complete (digit groups, spelled names, addresses, dates, self-repairs, look-up pauses), contrasts where the same words end the turn or not depending on the agent's question, and short complete answers.

\begin{table}[t]\centering\small\setlength{\tabcolsep}{3.5pt}
\begin{tabular}{@{}lccc@{}}\toprule
Training text & Synth./16 & AppTek & Basis \\\midrule
zero-shot & -- & 0.688 & 0.583 \\
real text only & 0 & 0.711 & 0.660 \\
+ small synthetic set & 2 & 0.719 & 0.656 \\
+ small synthetic set & 4 & 0.721 & 0.652 \\
+ hard holds, English & 3 & 0.717 & 0.668 \\
+ hard holds, 14 langs. & 3 & 0.729 & 0.658 \\
\bottomrule\end{tabular}
\caption{\textbf{Synthetic call transcripts raise text-model AUROC on AppTek slightly (one run each, on the selection-gate prompts); on held-out Basis three of the four synthetic mixes are lower than real text only.} Qwen3.5-0.8B with LoRA; real text = Basis, Taskmaster and MultiWOZ; the small set has 387 dialogues, the hard-hold sets 3{,}000 (English) and 10{,}800 (14 languages). AUROC of the end-of-turn token probability on 3,000 real AppTek prompts (never trained on, but used as the selection gate between these text models; same calls as the AppTek test) and on a 6,000-prompt held-out Basis sample (casual meetings; also the checkpoint-selection set). One run each, no intervals. Same recipe and seed; only the synthetic share of each batch of 16 changes.}
\label{tab:text}\end{table}

\paragraph{Transcripts.} We fine-tune Qwen3.5-0.8B \citep{qwen35} with LoRA \citep{hu2022lora} to predict the end-of-turn token after the caller's partial transcript, given the previous agent turn. Training data is Basis, Taskmaster and MultiWOZ user turns \citep{byrne2019taskmaster,zang2020multiwoz22} with a varying share of synthetic dialogues. On 3{,}000 AppTek prompts, AUROC rises from \txtConeA{} without synthetic data to \txtCthreebA{} with the 14-language set (Table~\ref{tab:text}). These prompts come from the same 208 calls as the AppTek test and served as the selection gate between the text models, and each value is one run without an interval, so the gain is suggestive. On held-out Basis the synthetic mixes score \txtCsynB{} to \txtCthreeB{} against \txtConeB{} without synthetic data, three of four lower. Adding the 13 non-English languages raised the English score (\txtCthreeA{} to \txtCthreebA). In a full detector, the better text column lowers the AppTek delay at 5\% by 6\dms{} (\denseJtwoF{} to \denseJthreeF\dms; Appendix~\ref{app:judge}), which is far inside the intervals.

\paragraph{Audio.} Each synthetic turn was synthesised in one pass with Chatterbox Multilingual \citep{chatterbox}, in a voice cloned from a Smart Turn training clip. A wav2vec~2.0 forced aligner \citep{baevski2020wav2vec} found the word ends, and the turn was cut open after the words at its marked pause points (up to three), so the speech before each pause was spoken mid-sentence. Pauses of 0.25--2.0\,s were inserted at the cuts, 3\,s of silence followed the turn, and a low noise floor was added, so no pause is digital silence. Synthesising each part separately, which we tried first, gave the holds end-of-turn prosody, so it was not used. Trained on 3{,}000 such turns, the audio model fits held-out synthetic turns well (validation cross-entropy 0.19). On AppTek it is the slowest source at 5\%, at \aptSYNF\dms, which is \(302\)\dms{} slower than Smart Turn used as is (synthetic minus Smart Turn \xSYNstF\dms{} \xSYNstFci). It is also slower at 10\% (\xSYNstT\dms{} \xSYNstTci). The upper end of its 5\% interval reaches the 2.0\,s timeout. Smart Turn separates the synthetic holds from turn ends less well (AUROC 0.66 at 0.2\,s) than real HarperValleyBank ones (0.73), so the holds are not trivially easy. A possible explanation is that the model learns cues of the synthesis pipeline, such as prosody at cut points and clean pause edges, as detectors can learn silence artefacts \citep{mueller2021silence}. We tested one TTS system and one text author.

\section{Analysis: where the delay at 5\% comes from}
\label{sec:analysis}
\begin{figure}[t]
\centering\includegraphics[width=\columnwidth]{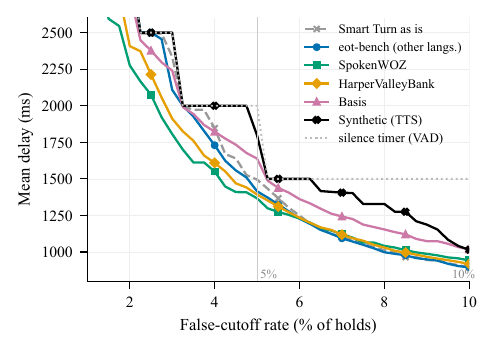}
\caption{\textbf{On AppTek, delay falls steeply between 5\% and 10\% false cutoffs, and the task-call sources and Smart Turn converge by 10\%.} The fastest policy at each budget (harness sweep). Below 5\% every curve approaches the silence timer, because the timeout must outlast the longest holds.}
\label{fig:frontier}
\end{figure}

Figure~\ref{fig:frontier} shows the full trade-off. On AppTek about 5\% of holds last longer than 1.5\,s, so at the 5\% budget every policy needs a timeout of at least 2.0\,s, and every selected 5\% policy uses a 1.0\,s action delay and a 2.0\,s timeout. The selected policies detect only \detMin{} to \detMax\% of turn ends before the timeout: \detSW\% for SpokenWOZ, \detEB\% for the eot-bench-source model, \detST\% for Smart Turn used as is and \detSYN\% for the synthetic model. Every missed end of turn costs the full timeout. At this budget, the delay mostly measures how many turn ends a model confirms at the 1.0 to 1.4\,s checks without firing on the few long holds. This is also why the 5\% intervals are wide and asymmetric.

This affects model selection. Over nine related detectors on AppTek (descriptive, no intervals), AUROC over all checks ranks the 5\% and 10\% delays closely (Spearman 0.73 and 0.88), while AUROC over checks at 1.0\,s or later does not (0.40 and $-0.37$), so we select with the harness delay rather than with ranking scores.

\section{A detector trained on outside data only}
\label{sec:ext}
\begin{table*}[t]\centering\footnotesize\setlength{\tabcolsep}{3.4pt}
\begin{tabular}{@{}llrrrrrrr@{}}\toprule
& & \multicolumn{2}{c}{English, 2{,}288 rows} & \multicolumn{2}{c}{English, new rows} & \multicolumn{2}{c}{14 languages} & NVT-Ext $-$ row \\\cmidrule(lr){3-4}\cmidrule(lr){5-6}\cmidrule(lr){7-8}\cmidrule(l){9-9}
System & mode & @5\% & @10\% & @5\% & @10\% & @5\% & @10\% & new rows @5\% [95\% CI] \\\midrule
LiveKit v1.1 & S & 810 & 414 & 918 & 510 & 542 & 334 & $+$331 [171, 550] \\
p99lab turn-1 & F & 912 & 529 & 1{,}035 & 628 & -- & -- & $+$214 [64, 440] \\
Cartesia Ink 2 & F & 1{,}027 & 968 & 2{,}000 & 950 & -- & -- & $-$750 [$-$900, 190] \\
\textbf{NVT-Ext (ours)} & F & 1{,}074 & 734 & 1{,}250 & 848 & 839 & 613 & -- \\
JoinIn Baton & S & 1{,}111 & 749 & 1{,}282 & 843 & -- & -- & $-$33 [$-$192, 161] \\
Gradium & F & 1{,}112 & 785 & 1{,}211 & 825 & 902 & 681 & $+$39 [$-$170, 200] \\
LiveKit v1.1-mini & S & 1{,}124 & 738 & 1{,}189 & 795 & 744 & 509 & $+$60 [$-$98, 247] \\
NVT-Lite (ours)$^*$ & F & 1{,}144 & 728 & 1{,}232 & 764 & -- & -- & $+$17 [$-$171, 192] \\
p99lab turn-1-mini & F & 1{,}169 & 862 & 1{,}242 & 892 & -- & -- & $+$7 [$-$154, 223] \\
Inworld SAVA & F & 1{,}299 & 885 & 1{,}321 & 951 & 900 & 678 & $-$71 [$-$255, 115] \\
ultraVAD & S & 1{,}321 & 891 & 1{,}454 & 958 & 881 & 676 & $-$204 [$-$360, $-$31] \\
AssemblyAI & F & 1{,}381 & 906 & 1{,}446 & 978 & -- & -- & $-$196 [$-$401, $-$14] \\
Smart Turn v3.2 & S & 1{,}384 & 956 & 1{,}427 & 1{,}015 & 917 & 695 & $-$177 [$-$353, 4] \\
Deepgram Flux & F & 1{,}409 & 826 & 1{,}462 & 915 & -- & -- & $-$212 [$-$366, $-$14] \\
VAP & F & 1{,}724 & 1{,}048 & 1{,}741 & 1{,}191 & 981 & 735 & $-$492 [$-$689, $-$293] \\
Soniox & F & 2{,}000 & 789 & 2{,}000 & 907 & 856 & 548 & $-$750 [$-$937, $-$382] \\
GPT Realtime 2 & F & 2{,}000 & 959 & 2{,}000 & 1{,}018 & 983 & 733 & $-$750 [$-$937, $-$391] \\
\midrule
eot-bench src., 3 seeds$^*$ & F & 1{,}203 & 720 & 1{,}293 & 789 & -- & -- & $-$43 [$-$215, 140] \\
\bottomrule\end{tabular}
\caption{\textbf{eot-bench v1.1}: delay (ms) at 5\% and 10\% false cutoffs, each system in the mode its committed predictions declare (S: single check at 0.2\,s; F: first crossing on its own score trace), unmodified harness at commit 59a00e4. New rows: the 1{,}888 accented and short English rows that none of our evaluations had used. 14 languages: mean over the 14 languages for systems with results in all of them (NVT-Ext: English from this read, the other 13 from an earlier evaluation of the same model on unchanged data). Columns 3--8 are delays; the 14-language mean of NVT-Ext is optimistic, since it was selected on those rows. Intervals resample 1{,}978 units (96 general conversations, 800 accented turns, 1{,}082 short-reply sources), uncorrected. The harness charges no compute; NVT-Ext's text models cost about \xcSum\,ms per new word on our laptop GPU (\S\ref{sec:ext}). $^*$Trained on eot-bench's other languages, so not eligible for the leaderboard; shown for comparison. Committed predictions from the harness repository; ours scored once.}
\label{tab:ext}\end{table*}

The models above use audio and the Smart Turn score only. This section asks the same question from the benchmark's side: how far a detector trained only on outside sources gets on eot-bench's own leaderboard. NVT-Ext (for external data) adds the transcript and never saw eot-bench data. It is the judge of Appendix~\ref{app:judge} with the text model trained without synthetic data: a one-hidden-layer MLP (128 units) over seven inputs, the Smart Turn v3.2 logit, the end-of-turn logit of the Qwen3.5-0.8B LoRA text scorer (trained on Basis, Taskmaster and MultiWOZ user turns), whether user words are visible, the pause length, a zero-shot Qwen2.5-1.5B score \citep{qwen2025qwen25}, the time since the last visible word and the number of visible words. It is trained on Basis pause checks, and its logit is averaged with the mean of the Smart Turn and zero-shot Qwen2.5-0.5B logits. Its transcript is the benchmark's own word timings, which the harness supplies with a 0.5\,s lag; it runs no speech recogniser, so in deployment its text would come from ASR, with recognition errors and extra delay that these numbers do not include. Unlike the study models (\S\ref{sec:task}), it scores every 0.1\,s from 0.2 to 3.0\,s and acts at the first threshold crossing on that score trace; the harness accepts any score trace, and p99lab turn-1 and several other committed entries are scored the same way. Basis trains only its text scorer and its small judge; its audio comes from Smart Turn, unlike the Basis-trained audio model of Table~\ref{tab:e1}. It was chosen among related detectors over about 40 counted evaluations on eot-bench's general English rows and its other 13 languages, so its numbers there are optimistic; the new v1.1 rows were never used.

Table~\ref{tab:ext} compares it with every system that has committed v1.1 predictions, each in the mode its predictions declare: S systems are scored on their score at 0.2\,s only, F systems at the first crossing of their score trace. On the new rows, the only clean ones, NVT-Ext is \exRankNewFw{} of \exNsys{} at both budgets (\exNewF{} and \exNewT\dms). On all 2{,}288 English rows, which include the reused general rows, it is \exRankFw{} at 5\% (\exAllF\dms) and \exRankTw{} at 10\% (\exAllT\dms), where the next systems are within a few milliseconds. LiveKit v1.1 (\lkAllF\dms) and p99lab turn-1 (\tOneAllF\dms) are faster, by \exLKallF\dms{} \exLKallFci{} and \exTOallF\dms{} \exTOallFci{} (NVT-Ext minus each). Cartesia Ink 2 is ahead at 5\% on all rows (\carAllF\dms) but at the timeout on the new rows (\carNewF\dms), so the pooled order at 5\% is fragile; Baton, Gradium and LiveKit v1.1-mini are within the intervals. With every system scored at the first crossing, the leading order is unchanged (LiveKit v1.1 \fcLKF, turn-1 \fcTOF, Cartesia \fcCAF, NVT-Ext \fcEXF, Baton \fcBTF\dms). The new rows alone give the same picture: NVT-Ext is behind LiveKit v1.1 (\exLKnewF\dms{} \exLKnewFci) and turn-1 (\exTOnewF\dms{} \exTOnewFci), level with Baton (\exBTnewF\dms{} \exBTnewFci) and v1.1-mini (\exLKMnewF\dms{} \exLKMnewFci), faster than Deepgram Flux (\exFXnewF\dms{} \exFXnewFci), and faster than Smart Turn at 10\% (\exSTnewT\dms{} \exSTnewTci) but only on point estimate at 5\% (\exSTnewF\dms{} \exSTnewFci). Short replies are its weakest cohort (\exShF\dms{} at 5\%, against \lkShF{} for LiveKit v1.1), where two or three words follow a single agent prompt. It is level with the eot-bench-trained detectors on the new rows (NVT-Ext minus the three-seed eot-bench-source model \exEBnewF\dms{} \exEBnewFci, minus NVT-Lite \exNLnewF\dms{} \exNLnewFci). Over 14 languages its mean is \exLangF\dms{} at 5\%, \exLangRankFw{} of the \exLangN{} systems with results in every language, after LiveKit v1.1 (\lkLangF) and v1.1-mini (\lkmLangF); 13 of its 14 language scores come from the reused rows, so this mean is optimistic; at 10\% it is \exLangRankTw.

The harness charges no compute to any system. On our laptop GPU (RTX 3060), NVT-Ext's three text models take \xcQa, \xcQb{} and \xcCt\dms{} per call (median, batch 1; the Qwen3.5 time is without its optimised linear-attention kernel) and run only when the transcript changes, and Smart Turn takes \xcSt\dms{} per check on the CPU. On this hardware a check right after a new word needs about \xcSum\dms{} of GPU time, plus \xcSt\dms{} of CPU for Smart Turn in parallel, unless the text calls are batched or cached; the delays above do not include it.

\section{Discussion}

\paragraph{Detectors built on this architecture.} The author also built larger detectors from this architecture, trained and selected on eot-bench's other languages, so they are not eligible for its leaderboard; Table~\ref{tab:ext} shows NVT-Lite and the eot-bench-source model for comparison only. The same shrinkage appears for them on AppTek: NVT-Lite, the mean of the two eot-bench-source models of Table~\ref{tab:e1}, is \hoCzSTFabs\dms{} faster than Smart Turn at 5\% on the eot-bench test halves, while on AppTek the difference shrinks to \dSTnvtF\dms{} \dSTnvtFci{} (Smart Turn minus NVT-Lite).

\paragraph{What to train on.} The clearest lesson is negative: the casual and meeting corpora we tested made call detectors slower than standalone Smart Turn at 10\%, also under a matched schedule with three seeds. At 5\%, SpokenWOZ beats standalone Smart Turn in both runs, and HarperValleyBank (original run only) and the eot-bench source are faster on point estimate only; the 5\% gap to the casual corpora is smaller once the schedule is matched. This reading is post hoc (H1 failed) and cannot separate speech genre from label construction (word gaps or segment times for casual and meeting sources, turns or VAD spans for task calls); the synthetic model shares AppTek's VAD spans and is the slowest at 5\%, so labels alone do not explain the ranking.

\paragraph{How to read benchmark gains.} A model trained on a benchmark's own source wins all its folds yet keeps only a small part of its English lead over a task-call corpus on calls recorded elsewhere (none detectable at 5\%, a small one at 10\%); AppTek gains did not carry over to eot-bench English (Appendix~\ref{app:proxy}), and our detectors' margins shrink in the same way. On new rows from the benchmark's own release the lead comes back (\S\ref{sec:v11}), so a fresh split of the same benchmark is not an independent test.

\section*{Limitations}
One architecture. Table~\ref{tab:e1} has one training run per source; the matched rerun has three seeds, and single runs of one source differ by up to \mrOTOrangeF\dms{} at 5\%. Our intervals resample conversations, not seeds. The sources differ in more than domain:
\begin{itemize}\setlength\itemsep{0pt}
\item \emph{Training schedule and query construction.} In Table~\ref{tab:e1}, SpokenWOZ, Basis, otoSpeech and AMI used an encoder learning rate of $5\times10^{-5}$, a coarser checkpoint grid and 2 to 3 nominal epochs, against $2\times10^{-5}$ and 1.5 epochs for the others, and took turn-end checks after the other party had started speaking (Table~\ref{tab:train}). The rerun of \S\ref{sec:mr} removes both differences, but it was run after the AppTek results were known, so it is a robustness check, not a confirmatory test.
\item \emph{Labels and audio.} Pause labels come from different constructions (Table~\ref{tab:sources}). SpokenWOZ and HarperValleyBank are 8\,kHz telephone audio, while Basis, otoSpeech and AMI are wideband, so channel and domain are confounded among the outside sources; the wideband-only check in \S\ref{sec:e1} addresses this only for the test side.
\item \emph{Languages.} Most outside sources are English, while the eot-bench-source models are multilingual. We therefore compare the two tests in English only.
\end{itemize}
AppTek dialogues are role-played with human agents, and the release has fewer speakers than calls, so a speaker can recur across our calls and the conversation-level intervals do not measure transfer to unseen speakers. Its silences come from VAD rather than hand labels, and 5\% delays sit in the timeout regime. The author used AppTek prompts and turns from the same calls as development checks for other models, including the text models in Table~\ref{tab:text}; the six confirmatory audio models were frozen before any such use. The declared protocol is self-timestamped (chronology in Appendix~\ref{app:chrono}). The Open Yap control has 16 conversations. The v1.1 test was declared after all other results; its general rows are the English set of Table~\ref{tab:eb}, read many times while detectors were selected, so only its new rows are clean, and NVT-Ext was chosen over about 40 evaluations on those general rows and the other 13 languages. Its compute was timed on one laptop. Synthetic data comes from one TTS model and one text author.  This is single-author work.

\section*{Ethics, licences and AI assistance}
All corpora are public. Licences: eot-bench, AMI, HarperValleyBank and Open Yap CC BY 4.0; AppTek CC BY-SA 4.0, used for evaluation only as its card requests, and the derived turn segmentation is not redistributed. SpokenWOZ (CC BY-NC 4.0) and otoSpeech (oto Speech License v1.0, non-commercial research) are used for research only. Basis is used under its data licence, which does not allow redistribution (this study was developed using Basis Conversations 1500, published by Basis). Models trained on the non-commercial or restricted sources are not released. NVT-Ext uses Qwen2.5-0.5B, Qwen2.5-1.5B and Qwen3.5-0.8B (Apache-2.0) and is trained on Basis, Taskmaster-1/2/3 (CC BY 4.0) and MultiWOZ 2.2 (Apache-2.0); eot-bench v1.1 is CC BY 4.0.  The synthetic audio clones voices from the CC BY 4.0 Smart Turn training clips. The TTS watermark was disabled, because it could act as a learnable artefact; the audio was used only for training and is neither released nor used to imitate any person. The synthetic dialogues, the study's code and drafts of this text were produced with the help of an AI assistant (Claude). The author designed the study, checked every result against the run log and is responsible for the content. Compute: one consumer GPU (6\,GB); about 30 training runs for the study models (audio and text), plus 14 for the matched rerun.

\paragraph{Reproducibility.} One script generates every number from the stored predictions and harness outputs. Every result has an entry in a dated run log, next to the protocol entry that preceded it. The models, inputs and training settings are described in full (\S\ref{sec:recipe},  Appendix~\ref{app:impl}); code and model weights are not released. The protocol, the run logs and the analysis scripts are available from the author on request. The harness and the other systems' committed predictions are public, so Table~\ref{tab:ext} can be rerun for them.

\bibliography{refs}

\appendix
\begin{table*}[h]\centering\small\setlength{\tabcolsep}{4pt}
\begin{tabular}{@{}lrrrrrcc@{}}\toprule
Source & enc.\ LR & steps (ep.) & eval.\ every & kept step (ep.) & early-stop & phone & after other \\\midrule
eot-bench src.\ (A) & $2{\cdot}10^{-5}$ & 1{,}485 (1.5) & 100 & 700 (0.71) & 15\% conv. & no & no \\
eot-bench without ST (B) & $2{\cdot}10^{-5}$ & 1{,}485 (1.5) & 100 & 400 (0.40) & 15\% conv. & no & no \\
SpokenWOZ & $5{\cdot}10^{-5}$ & 2{,}935 (2.0) & 300 & 300 (0.20) & 7{,}717 & no & yes \\
HarperValleyBank & $2{\cdot}10^{-5}$ & 1{,}371 (1.5) & 100 & 400 (0.44) & 3{,}850 & yes & no \\
Basis & $5{\cdot}10^{-5}$ & 4{,}472 (2.0) & 300 & 600 (0.27) & 4{,}278 & no & yes \\
otoSpeech & $5{\cdot}10^{-5}$ & 2{,}719 (2.0) & 300 & 300 (0.22) & 6{,}737 & no & yes \\
Synthetic (TTS) & $2{\cdot}10^{-5}$ & 1{,}525 (1.5) & 100 & 800 (0.79) & 4{,}025 & yes & no \\
AMI & $5{\cdot}10^{-5}$ & 3{,}073 (3.0) & 300 & 300 (0.29) & 10{,}942 & no & yes \\
\bottomrule\end{tabular}
\caption{\textbf{Training schedule per source} (from the training logs). Every model uses batch 32, head learning rate $10^{-3}$, seed 640, and keeps the checkpoint with the lowest loss on its early-stopping set. The outside sources trained earlier (SpokenWOZ, Basis, otoSpeech, AMI) were evaluated every 300 steps, so the earliest checkpoint they could keep was step 300, and all four kept their first or second one; Table~\ref{tab:mr} retrains them on the eot-bench-source schedule. Early-stop: checks in the early-stopping set. Phone: simulated telephone channel. After other: turn-end checks taken after the other party had started speaking, which eot-bench never asks. eot-bench rows: English--Chinese fold.}
\label{tab:train}\end{table*}

\begin{table*}[h]\centering\small\setlength{\tabcolsep}{4pt}
\begin{tabular}{@{}lrrrrrr@{}}\toprule
& \multicolumn{3}{c}{5\% budget} & \multicolumn{3}{c}{10\% budget} \\\cmidrule(lr){2-4}\cmidrule(l){5-7}
System & in-sample & held out & cut-offs \% & in-sample & held out & cut-offs \% \\\midrule
Smart Turn as is & 1{,}495 & 1{,}484 & 5.1 & 896 & 895 & 10.1 \\
eot-bench src. & 1{,}415 & 1{,}427 & 5.2 & 895 & 893 & 10.2 \\
eot-bench{,} no ST & 1{,}454 & 1{,}441 & 5.2 & 892 & 889 & 10.2 \\
SpokenWOZ & 1{,}367 & 1{,}344 & 5.1 & 942 & 942 & 10.2 \\
HarperValleyBank & 1{,}393 & 1{,}390 & 5.1 & 918 & 918 & 10.1 \\
Basis & 1{,}639 & 1{,}592 & 5.1 & 1{,}018 & 1{,}015 & 10.1 \\
otoSpeech & 1{,}667 & 1{,}602 & 5.1 & 980 & 982 & 10.1 \\
AMI & 1{,}676 & 1{,}628 & 5.0 & 1{,}006 & 1{,}001 & 10.1 \\
Synthetic (TTS) & 1{,}797 & 1{,}781 & 4.4 & 1{,}015 & 1{,}040 & 10.0 \\
\midrule
Difference & \multicolumn{3}{c}{held out, 5\%} & \multicolumn{3}{c}{held out, 10\%} \\\midrule
SpokenWOZ $-$ src. & \multicolumn{3}{c}{$-$83 [$-$190, 15] (8\%)} & \multicolumn{3}{c}{$+$49 [19, 80] (100\%)} \\
Basis $-$ src. & \multicolumn{3}{c}{$+$165 [52, 262] (99\%)} & \multicolumn{3}{c}{$+$122 [78, 159] (100\%)} \\
otoSpeech $-$ src. & \multicolumn{3}{c}{$+$174 [42, 283] (98\%)} & \multicolumn{3}{c}{$+$90 [64, 118] (100\%)} \\
AMI $-$ src.\ (no ST) & \multicolumn{3}{c}{$+$187 [51, 304] (100\%)} & \multicolumn{3}{c}{$+$112 [83, 142] (100\%)} \\
Smart Turn $-$ src. & \multicolumn{3}{c}{$+$57 [$-$11, 127] (90\%)} & \multicolumn{3}{c}{$+$2 [$-$24, 27] (56\%)} \\
SpokenWOZ $-$ Smart Turn & \multicolumn{3}{c}{$-$140 [$-$262, $-$27] (2\%)} & \multicolumn{3}{c}{$+$47 [19, 77] (100\%)} \\
\bottomrule\end{tabular}
\caption{\textbf{Split-half check} (500 random halvings of the AppTek conversations, both directions): the policy is chosen on one half and scored on the other. Upper block: mean delay (ms) and realised false-cutoff rate on the held-out halves. Lower block: mean held-out difference (row minus reference), the 5th to 95th percentile over the 1{,}000 splits in brackets, and the share of splits with a positive difference. The halvings overlap, so the range describes split-to-split variation and is not a confidence interval.}
\label{tab:split}\end{table*}

\begin{table*}[t]\centering\small\setlength{\tabcolsep}{4pt}
\begin{tabular}{@{}lp{0.70\textwidth}l@{}}\toprule
Date (2026) & Event & Log \\\midrule
18 Oct & A larger detector (not reported here) frozen and held-out test halves opened (1st); eot-bench-source fold models A and B trained & R38--R41 \\
19 Oct & Two more larger detectors frozen; test halves opened 2nd to 4th & R49--R99 \\
19--20 Oct & full validation set scored with the official harness (5th opening) & R101--R102 \\
20--21 Oct & SpokenWOZ, Basis, otoSpeech and AMI models trained and scored on eot-bench & R104--R132 \\
21 Oct & AppTek development gate declared for other (text and judge) models & PROTOCOL \\
22 Oct & pilot: 1{,}000 AppTek turns, eot-bench-source models, NVT-Lite and Smart Turn only & R186 \\
27 Oct & protocol: hypotheses H1, H2 and experiments E1--E5 declared & PROTOCOL \\
8 Nov & implementation amendment (pairs, budgets, intervals), then E1 read; outside models first scored on AppTek & R201 \\
8--9 Nov & E2--E4; HarperValleyBank and synthetic models (exploratory, declared before their own numbers) & R204--R224 \\
9 Dec & matched rerun declared, then trained and scored (post hoc, Table~\ref{tab:mr}) & R234--R236 \\
10 Dec & eot-bench v1.1 read declared, then run once per frozen model (Tables~\ref{tab:v11} and \ref{tab:ext}) & R238 \\
\bottomrule\end{tabular}
\caption{\textbf{Chronology} from the dated protocol and run log. The six confirmatory audio models were frozen before the protocol, and the four outside models had no AppTek score before E1.}
\label{tab:chrono}\end{table*}

\section{Implementation details}
\label{app:impl}
\textbf{Audio model.} Whisper-tiny encoder with positional embeddings cut to 400 frames (8\,s), fine-tuned in fp16 autocast. Log-Mel features are computed in the graph from the cropped waveform, followed by attention pooling. The head reads the pooled vector (384 dimensions), a 64-dimensional text slot that is always zero, and six standardised scalars. Only the Smart Turn logit and the pause length are unmasked (only the pause length for the AMI model and the no-Smart-Turn eot-bench model). MLP with 128 hidden units, GELU, dropout 0.3. Encoder learning rate $2\times10^{-5}$ (eot-bench folds, HarperValleyBank, synthetic) or $5\times10^{-5}$ (SpokenWOZ, Basis, otoSpeech, AMI); head $10^{-3}$; weight decay 0.01; gradient clipping 1.0; batch 32; seed 640; steps, validation interval and the kept checkpoint per source in Table~\ref{tab:train}. Augmentation: gain $\times[0.5,2]$ and white noise at 10 to 40\,dB SNR with probability 0.5. HarperValleyBank and synthetic models also pass each crop through a simulated phone channel (noise floor, band limit, $\mu$-law). Early stopping on held-out conversations of the same source (sizes in Table~\ref{tab:train}). Training checks: every check 0.2 to 1.4\,s inside each hold and end-of-turn silence.

\textbf{eot-bench folds.} (en, zh), (ar, ko), (de, ja), (es, tr), (fr, hi), (id, nl), (it, pt). Each language is split by conversation into a development half (used to train the other folds' models) and a test half. eot-bench scores in this paper use the full validation set, with each language scored by the fold model that did not see it.

\textbf{AppTek and HarperValleyBank construction.} Customer (caller) channel only, at 16\,kHz (HarperValleyBank resampled from 8\,kHz). A turn is consecutive customer segments until an agent segment starts at least 0.2\,s later. Silences are Silero VAD v5 silences of at least 0.1\,s inside the turn, rounded to 0.1\,s, plus the final silence up to the agent's start (at most 5\,s); 0.3\,s of audio before the first segment is kept. HarperValleyBank: 4{,}285 candidate turns from 1{,}446 calls, of which 3{,}704 have a usable VAD silence; these contain 3{,}907 holds.

\section{Text models and detectors}
\label{app:judge}
\textbf{Text models.} Qwen3.5-0.8B, LoRA rank 16 ($\alpha=32$) on the attention and linear-attention projections, constant learning rate $2\times10^{-4}$, 2{,}000 steps of 16 prompts, binary cross-entropy on the end-of-turn token logit. The prompt is the previous agent turn and the caller's normalised partial transcript; prefixes ending at a pause are holds and the full turn is the end of turn. The checkpoint is selected on held-out Basis.

\textbf{Detectors.} The detectors in \S\ref{sec:syn} and Appendix~\ref{app:proxy} are small MLP judges. They read the Smart Turn logit, the text logit, the pause length, a zero-shot Qwen2.5-1.5B score, the time since the last word and the word count, are trained on Basis pause checks, and are averaged with a fixed audio--text baseline. They are scored on a 0.1\,s check grid on AppTek. At 5\%, the judge with the earlier text model scores \denseJtwoF\dms, the judge with the 14-language synthetic text model \denseJthreeF\dms, and Smart Turn alone \denseJstF\dms{} on this grid.

\section{When the two tests disagree}
\label{app:proxy}
Three changes looked better on AppTek and were worse on eot-bench English (Table~\ref{tab:proxy}).

\begin{table}[H]\centering\small\setlength{\tabcolsep}{3pt}
\begin{tabular}{@{}lrr@{}}\toprule
Change (delay @5\%, ms) & AppTek & eot-b.\ en \\\midrule
SpokenWOZ vs eot-bench src. & $-48$ & $+388$ \\
judge, earlier synth.\ text & $-17$ & $+305$ \\
judge + HVB audio & $-68$ & $+105$ \\\bottomrule
\end{tabular}
\caption{Changes that looked better on AppTek and were worse on eot-bench English (first crossing; negative = faster). Row 1: audio models from Table~\ref{tab:e1}. Rows 2 and 3: detectors from the author's engineering work (Appendix~\ref{app:judge}). Each is compared with the same reference detector, the last one evaluated on eot-bench. Row 2 was measured on a 1{,}000-turn AppTek subset. Row 3 averages the reference-type judge with the HarperValleyBank audio model; it was selected after that audio model alone had missed its declared check, so it is post hoc.}
\label{tab:proxy}\end{table}

\setcounter{dbltopnumber}{2}\renewcommand{\dbltopfraction}{0.85}
\section{Split-half check of policy selection}
\label{app:split}
For 500 random halvings of the \aptConv{} AppTek conversations, we choose each system's policy on one half and score it on the other, in both directions. At 5\%, held-out delays are within \shGapMax\dms{} of the in-sample delays of Table~\ref{tab:e1}, and the realised false-cutoff rate averages \shCutMin{} to \shCutMax\%. Table~\ref{tab:split} gives every system and the H1 pairs; the synthetic model minus Smart Turn is \shSYNF{} / \shSYNT\dms{} at 5\% / 10\%. Every sign matches Table~\ref{tab:e1}.

\section{Additional results}
\label{app:extra}
\begin{table}[H]\centering\small\setlength{\tabcolsep}{3.2pt}
\begin{tabular}{@{}lrrrrrrr@{}}\toprule
Lang. & ST & eb & eb$^-$ & SW & Ba & oto & AMI \\\midrule
ar & 816 & 727 & 712 & 858 & 814 & 845 & 900 \\
de & 958 & 870 & 840 & 1{,}015 & 1{,}031 & 1{,}020 & 1{,}010 \\
en & 1{,}045 & 942 & 942 & 1{,}330 & 1{,}178 & 1{,}273 & 1{,}287 \\
es & 1{,}008 & 828 & 690 & 1{,}018 & 1{,}081 & 1{,}086 & 1{,}189 \\
fr & 839 & 616 & 565 & 859 & 863 & 910 & 898 \\
hi & 637 & 502 & 549 & 700 & 621 & 667 & 700 \\
id & 933 & 841 & 845 & 928 & 1{,}034 & 1{,}017 & 975 \\
it & 984 & 762 & 632 & 1{,}098 & 1{,}050 & 1{,}059 & 1{,}030 \\
ja & 823 & 371 & 369 & 753 & 817 & 875 & 983 \\
ko & 738 & 576 & 588 & 734 & 786 & 747 & 823 \\
nl & 921 & 829 & 822 & 909 & 987 & 961 & 935 \\
pt & 834 & 709 & 733 & 886 & 882 & 884 & 941 \\
tr & 1{,}097 & 1{,}089 & 943 & 1{,}038 & 1{,}167 & 1{,}332 & 1{,}297 \\
zh & 892 & 828 & 830 & 926 & 1{,}012 & 958 & 1{,}001 \\
\bottomrule\end{tabular}
\caption{eot-bench delay @5\% (ms) per language. ST: Smart Turn as is; eb / eb$^-$: eot-bench-source model with / without the Smart Turn input; SW SpokenWOZ, Ba Basis, oto otoSpeech; AMI was trained without the Smart Turn input and compares with eb$^-$.}
\label{tab:perlang}\end{table}

Open Yap (16 conversations): all eight systems scored there (Smart Turn, both eot-bench-source models, NVT-Lite, SpokenWOZ, Basis, otoSpeech, AMI) at 5\% lie between \oyFmin{} and \oyFmax\dms, at the 1.5\,s timeout, and at 10\% between \oyTmin{} and \oyTmax\dms; every input-matched difference at 5\% lies within 7\dms{} of zero.

\section{Chronology}
\label{app:chrono}
Table~\ref{tab:chrono} dates each step of the study, so the order of freezes, declarations and reads can be checked against the run log.

\end{document}